# Surface graph convolutional neural networks for surface energy prediction and equilibrium morphology of inorganic crystals

Chenglong Qin [1,*], Xiangyan Luo [2], Zhixiang Fan [1], Qunchao Fan [1,#]

[1] *College of Science, Key Laboratory of High Performance Scientific Computation, Xihua University, Chengdu 610039, China*

[2] *College of Big Data and Information Engineering, Institute of New Optoelectronic Materials and Technology Guizhou University, Guiyang 550025, China*

[*] Corresponding author. E-mail address: clqin@xhu.edu.cn

[#] Corresponding author. E-mail address: fanqunchao@mail.xhu.edu.cn

---

## Abstract

Crystal surfaces govern heterogeneous catalysis, corrosion resistance, crystal growth, and the equilibrium morphology of functional materials, yet the underlying surface energy is costly to obtain. Machine-learning surrogate models offer a promising route, but their graph representations are designed for three-dimensionally periodic crystals and break down at surfaces where periodicity along the surface normal is truncated. Here we present the surface graph convolutional neural network (SGCNN), which embeds the bulk crystal into the slab graph to preserve the bulk coordination environment of surface atoms and remedy the broken periodicity. Trained on nearly $1.8×10^4$ surface samples, the model predicts surface energies with an MAE of 7.6 meV $Å^{-2}$ and $R^2=0.88$, a 12% reduction in error compared with CGCNN (8.6 meV $Å^{-2}$). We further demonstrate that the model trained on computationally cheaper surfaces can be extrapolated to complex surfaces that are expensive to calculate. Moreover, the model achieves DFT-level accuracy in predicting Wulff morphologies and recovers 11 out of 18 experimentally observed facets for 10 of 12 intermetallic compounds, providing valuable data for the community.

# 1 Introduction

Crystal surfaces are the primary sites of chemical processes underlying energy conversion, corrosion, and heterogeneous catalysis. Indeed, an estimated 90% of industrial chemical reactions involve solid surfaces. The under-coordinated atoms and dangling bonds that confer surface reactivity also govern key interfacial properties, including the work function, dissolution resistance and crystal growth morphology.[1,2] These phenomena are fundamentally linked to a central thermodynamic descriptor: the surface energy $\gamma$, defined as the excess free energy per unit area associated with a crystal surface of a given crystallographic orientation.[3,4] The relative surface energies of different crystallographic facets determine the equilibrium morphology of a crystal and, consequently, influence its catalytic activity, selectivity and resistance to sintering.[1,5,6]

Despite their importance, surface energies remain challenging to determine experimentally and computationally demanding to calculate. Experimental estimates are typically obtained from contact-angle measurements, Wulff-shape analysis of equilibrated crystallites or cleavage experiments. However, these approaches often yield effective values averaged over multiple crystallographic orientations in polycrystalline samples, with uncertainties that can exceed 10%.[3,7] First-principles calculations based on density functional theory (DFT) provide a more systematic approach, in which the surface energy $\gamma$ is calculated from the energy difference between a stoichiometric slab and an equivalent amount of bulk material, normalized by the total area of the two surfaces generated.[8,9] Nevertheless, reliable calculations require careful convergence tests with respect to slab thickness, vacuum spacing, k-point sampling and dipole corrections for each crystallographic facet. Moreover, the number of symmetry-inequivalent surface terminations increases rapidly with the chemical complexity of the compound, further amplifying the computational cost. For ternary intermetallic compounds, which may exhibit a dozen or more distinct terminations per facet, constructing a comprehensive Wulff morphology can therefore require an extensive computational campaign rather than a routine calculation.[1,4]

Two advances have begun to alleviate these computational constraints. The first is the systematic development of surface databases through high-throughput DFT calculations. Tran et al. established an extensive database of elemental surfaces, reporting surface energies for more than 100 surfaces across approximately 70 elements and revealing systematic trends across the periodic table.[3] Building on this approach, Palizhati et al. extended high-throughput surface calculations to intermetallic compounds, generating 3,033 surfaces across 36 elements and 47 space groups, and developed a convolutional descriptor to interpolate their surface energies.[4] More recently, the SurFF foundation model integrated active learning with high-throughput DFT calculations to identify 12,553 unique surfaces across 2,618 crystals, encompassing unary, binary and ternary compounds in six crystal systems. The resulting model achieved a prediction accuracy of 3 meV $Å^{-2}$ at substantially lower computational cost than direct first-principles calculations.[1] Beyond surface energies, related efforts have extended high-throughput approaches to the prediction of work functions,[2] facet stability,[10,11] and surface stability under reaction conditions.[6,12]

The second major advance has been the application of machine learning to surface energy prediction. Early studies modelled surface energy as a function of bulk-derived descriptors, including cohesive energy, melting point, atomic radius and electronegativity, using artificial neural networks, support vector machines and genetic programming.[7,13–16] Although computationally efficient and relatively interpretable, these approaches are fundamentally limited by their reliance on bulk properties: they characterize the constituent elements rather than the local atomic environments of individual facets and therefore cannot adequately distinguish between different surface terminations of the same compound.[5,17] Subsequent studies sought to overcome this limitation by incorporating structural information, either through explicit feature engineering of slab geometries[18,19] or by directly learning atomic-environment representations from structural data.[20,21]

Graph neural networks (GNNs) have emerged as a powerful framework for representing atomistic structures, naturally mapping crystals onto graphs in which atoms are represented as nodes and interatomic interactions as edges. The crystal graph convolutional neural network (CGCNN), introduced by Xie and Grossman, established a widely adopted architecture for crystal property prediction, combining local convolutions over neighboring atoms within a distance cutoff, graph-level pooling and fully connected readout layers. A single model trained on the Materials Project database demonstrated the ability to predict diverse properties, including formation energies, band gaps and elastic moduli.[22] Subsequent developments in message-passing neural networks,[23,24] continuous-filter convolutions,[25] and deep tensor networks[26] have further expanded the architectural foundations of crystal GNNs, while distance-based representations, exemplified by SchNet, have provided an effective means of encoding atomic geometry. More recent architectures have incorporated global attention mechanisms,[27] orbital information,[28] angle-dependent many-body terms,[29,30] line graphs,[30] geometric augmentation,[29] deeper architectures,[31,32] or attention over crystal graphs.[33,34] Reviews of the field are now abundant[35–39] and applications extend from property regression to synthesizability,[40–42] structure prediction,[43] heterogeneous catalysis,[44,45] and universal interatomic potentials.[20,46,47]

For crystalline surfaces, however, conventional crystal graph representations have a fundamental limitation. Standard crystal graphs are constructed by periodically replicating the unit cell and connecting neighboring atoms within a cutoff radius across periodic images in all three spatial directions. This representation is intrinsically designed for three-dimensional periodicity and does not adequately account for the reduced dimensionality of slab models, which are periodic within the surface plane but terminated by vacuum along the surface normal. Consequently, the coordination environments of surface atoms are artificially truncated. For example, an atom with nine neighbors in the corresponding bulk environment may be represented by only five or six neighbors in the slab-derived graph. Crucially, conventional graph representations do not explicitly distinguish between genuine undercoordination at a surface and the apparent loss of neighbors caused by the introduction of vacuum. This limitation can introduce systematic, coordination-dependent errors in the learned representations, particularly for open, high-index and low-coordination facets, where accurate descriptions of surface atomic environments are essential for predicting surface energies. Previous machine-learning approaches to surface properties have addressed related challenges through representations of adsorbate configurations,[48,49] reconstructed structures,[50–52] or slab-specific descriptors,[11,18] rather than directly learning the surface energies of pristine, unreconstructed crystal facets.

Here, we address this representation challenge by introducing a surface-specific graph construction that explicitly restores the missing atomic coordination. By embedding a bulk structural fragment into the slab graph along the surface normal, our approach reconstructs the local coordination environment of surface atoms, ensuring that atoms in the outermost layers retain the neighbors they would have in the corresponding bulk crystal. On this basis, we develop a surface graph convolutional neural network (SGCNN), which is trained on a unified dataset assembled from the three largest publicly available surface databases. We assess its predictive performance not only through conventional random data splits but also through two more demanding extrapolation tasks relevant to materials screening: generalization from unary and binary to ternary compounds, and from low- to high-index crystallographic facets. We further integrate the predicted surface energies into Wulff constructions to evaluate whether the model can reliably reproduce key descriptors of equilibrium morphology, including the weighted surface energy, shape factor and morphological anisotropy. Its ability to recover experimentally observed crystal facets is also examined. Finally, we implement a web-based platform to make the developed model accessible for practical surface energy prediction and crystal morphology analysis.

# 2. Methods

## 2.1 Data set

The training dataset was compiled from three independently developed surface databases, selected to provide complementary coverage of chemical composition and crystallographic facet complexity. The first source was the SurFF intermetallic surface database, comprising 12,553 unique surfaces across 2,618 crystals, including unary, binary and ternary compounds containing 49 metallic and metalloid elements and spanning six crystal systems.[1] The second was the intermetallic surface dataset reported by Palizhati et al., which contains 3,033 surfaces covering 36 elements and 47 space groups.[4] The third was the elemental surface database developed by Tran et al., which provides surface energies for more than 100 surfaces per element across approximately 70 elements, with maximum Miller indices of 2 for non-cubic crystals and 3 for cubic crystals.[3]

To the best of our knowledge, the merged dataset represents one of the most compositionally diverse collections of surface energies assembled to date. Characterizing its coverage before model training is essential, as the distribution of the available data defines the compositional and structural domain over which reliable predictions can be expected. Figure 1a shows the number of surface structures contributed by each element. In total, 76 elements are represented, although their contributions are highly uneven. Al and Si are the most extensively represented, each contributing more than $10^4$ surfaces. The late transition metals (Ni, Cu, Pd, Pt, Rh and Ir) contribute between $3 \times 10^3$ and $10^4$ surfaces, whereas the lanthanides, actinides and refractory early transition metals are represented by fewer than $10^3$ surfaces. Fig. 1b presents the distribution of surface energies. Most surfaces have energies between 0 and 0.2 eV $Å^{-2}$, with a pronounced maximum near 0.1 eV $Å^{-2}$ and a long tail extending beyond 0.25 eV $Å^{-2}$. The compositional distribution in Fig. 1c is comparatively balanced, with ternary, binary and unary compounds accounting for 45.4%, 42.8% and 11.8% of the surfaces, respectively. By contrast, the distribution of crystallographic facets in Fig. 1d reveals a pronounced underrepresentation of high-index surfaces. Specifically, 50.1% of the surfaces have a maximum Miller index of 1, while 46.9% have a maximum index of 2. Only 2.8% and 0.3% have maximum indices of 3 and 4, respectively. This bias towards low-index facets is consistent with the rapidly increasing number of distinct surface terminations at higher Miller indices, which makes their systematic enumeration computationally demanding. Consequently, high-index surfaces remain sparsely represented in the dataset, posing a significant challenge for model generalization beyond the predominantly low-index structures.

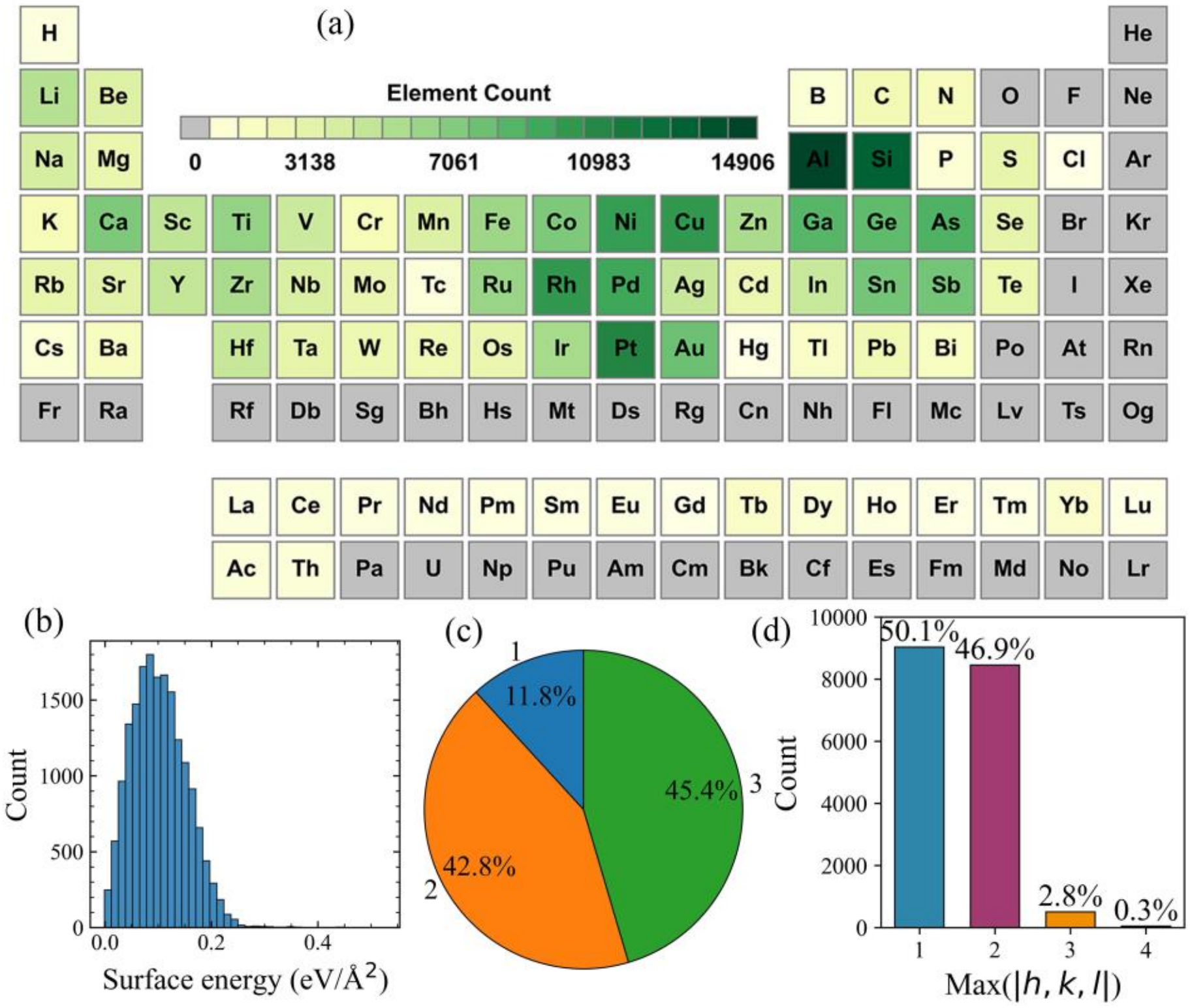

**Figure 1.** Composition and coverage of the surface data set. (a) Number of surfaces contributed by each element, on a logarithmic color scale from 0 (gray) to 14,906 (dark green). (b) Distribution of the PBE surface energy; the inset axis extends to 0.5 eV $Å^{-2}$ to show the high-energy tail. (c) Fraction of surfaces belonging to unary, binary, and ternary compounds. (d) Distribution of the maximum absolute Miller index of the surfaces.

## 2.2. Graph representation of a surface

An atomic structure can be represented as a graph $G_A = (V, E)$, where atomic sites are represented by nodes $v_i$ and interatomic bonds by edges $e_{ij}$. An edge is established between two nodes if their interatomic distance is smaller than a prescribed cutoff radius ($R$). For a bulk crystal, periodic boundary conditions are applied along all three spatial directions, and the unit cell is replicated as necessary to ensure that every atom in the primary cell is connected to all its neighbors within $R$ (Fig. 2c). The resulting graph provides a faithful local representation of the infinite periodic solid. This construction forms the basis of the crystal graph convolutional neural network (CGCNN) and many of its subsequent variants.[22]

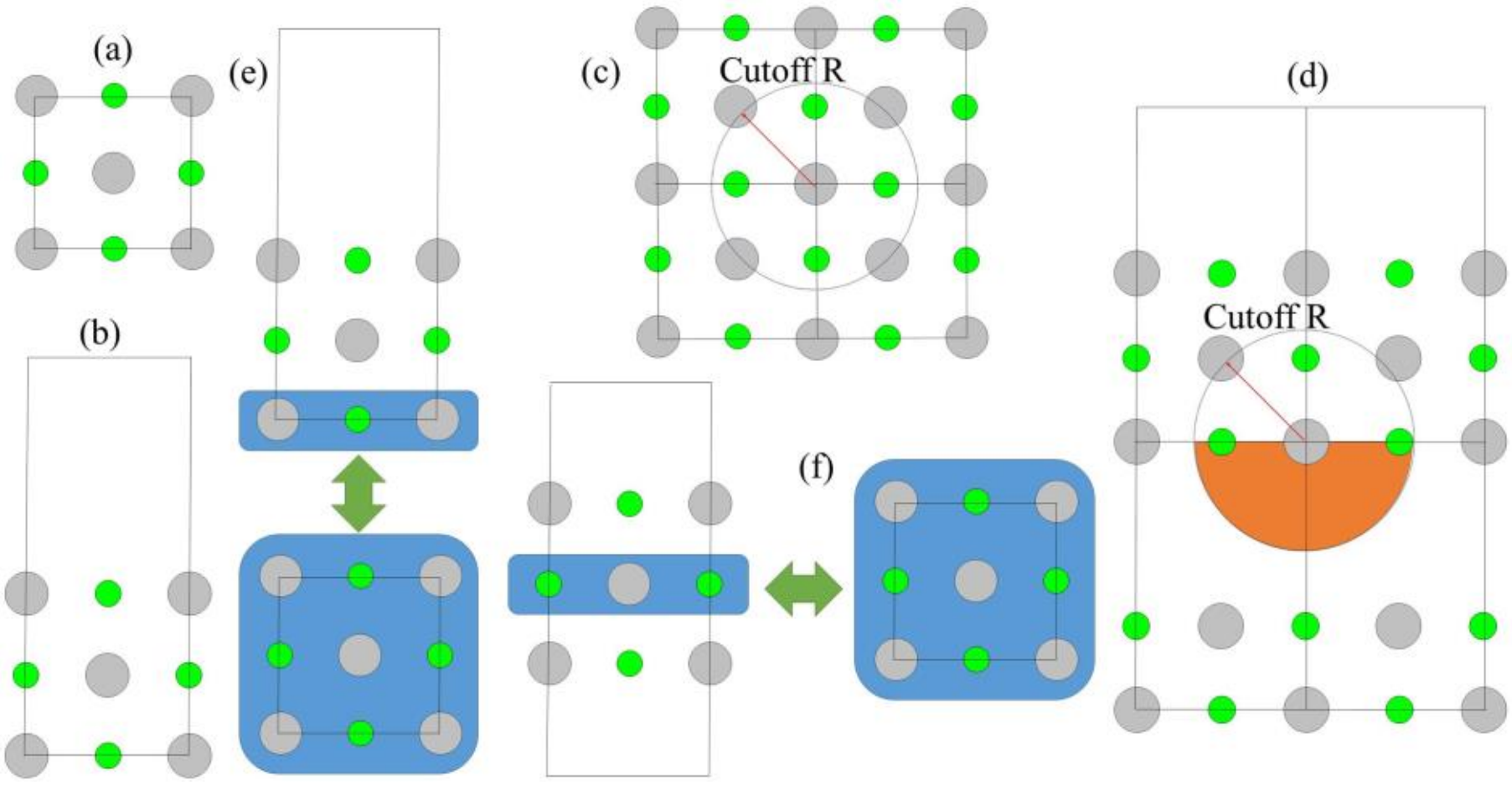

**Figure 2.** Construction of the crystal graph for a periodic solid and for a surface. (a, b) Two-dimensional projections of a solid and of a slab. (c, d) Periodic boundary conditions applied with a cutoff radius $R$ for the solid and for the slab; the orange region in (d) marks the neighbor shell that the vacuum removes. (e) Single-layer slab: the bulk crystal is appended beneath the slab so that the surface atoms recover their full coordination. (f) Symmetric two-layer slab: the bulk fragment is inserted at the mirror plane. The blue shading denotes the slab; the appended bulk serves only as a structural scaffold and does not contribute to the target energy.

A slab, however, violates this assumption. Although a surface is periodic in the two in-plane directions, periodicity along the surface normal is interrupted by the vacuum gap, which eliminates bonds between atoms in adjacent periodic images (Fig. 2d, orange region).[53] Consequently, a naively constructed graph represents a first-layer atom that has nine neighbors in the bulk as having only five or six, while atoms in the second layer may also lose neighbors. Because graph-level readout relies on pooling over atomic representations, this loss of connectivity alters the resulting graph embedding. Moreover, the extent of this alteration depends on the crystallographic facet, introducing a facet-dependent bias into the learned representations. The network may learn to compensate for this bias statistically, but it cannot intrinsically distinguish genuine surface undercoordination from the apparent loss of neighbors caused by the vacuum gap.

To address this limitation, we construct the surface graph by embedding the slab within its bulk crystalline environment. For a single-layer slab (Fig. 2e), a bulk fragment is appended to the slab along the surface normal, and bonds are established between atoms at the slab–bulk interface according to the same distance-based criterion. For a symmetric two-layer slab (Fig. 2f), the bulk fragment is inserted at the mirror plane, allowing both surfaces to recover their full bulk-like coordination environments. Importantly, the slab remains the sole region contributing to the target energy, whereas the appended bulk serves exclusively as a structural scaffold to restore the missing coordination shells. This construction is operationally equivalent to representing a semi-infinite crystal terminated by a surface and introduces only a modest increase in graph size, with no additional computational steps required at prediction time. We refer to the resulting architecture, which combines this surface-specific graph construction with the surface convolution operator introduced below, as the surface graph convolutional neural network (SGCNN).

SGCNN is formulated within the message-passing neural network (MPNN) framework,[23] in which node and edge representations are iteratively updated by aggregating information from local atomic environments. The message-passing procedure comprises several key steps:

**1. Initialization of node and edge features.** Node features are initialized by concatenating a one-hot encoding of the atomic number with the atomic coordination number (degree), while edge features are represented by a Gaussian expansion of the interatomic distance $r_{ij}$. The one-hot encoding covers 88 elements, from H to Pu, excluding noble gases. Although only 76 elements are present in the dataset, the remaining channels are retained to accommodate potential extensions of the dataset without changing the input dimensionality.

$$v_{\mathrm{i}} = \mathrm{Onehot}\left(\text{atomic number}\right) \tag{1}$$

$$e_{ij} = \exp\left[-\eta\left(r_{ij} - \mu\right)^2\right] \tag{2}$$

**2. Message passing.** The central operation of an MPNN is the iterative update of node representations through message passing. At each message-passing step, a node aggregates messages from its neighboring nodes and the corresponding connecting edges. The updates to the node and edge representations are defined as follows:

$$z_{ij} = v_i \oplus v_j \oplus e_{ij} \tag{3}$$

$$\mathrm{e}_{ij}^{'} = \mathrm{e}_{\mathrm{ij}} + LN\left[\mathrm{S}\left(W_1 z_{ij} + b_1\right) - \mathrm{R}\left(W_2 z_{ij} + b_2\right)\right] \tag{4}$$

$$z_{ij}^{'} = v_i \oplus v_j \oplus e_{ij}^{'} \tag{5}$$

$$\mathrm{v}_{i}^{'} = \mathrm{v}_{\mathrm{i}} + LN\left[\mathrm{S}\left(W_3 z_{ij}^{'} + b_3\right) - \mathrm{R}\left(W_4 z_{ij}^{'} + b_4\right)\right] \tag{6}$$

where $W_1$–$W_4$ and $b_1$–$b_4$ denote learnable weights and biases, respectively; S and R represent the sigmoid and ReLU activation functions, respectively; LN denotes layer normalization; and $\oplus$ represents concatenation along the feature dimension.

**3. Message aggregation.** These node-level representations are then combined to obtain a graph-level representation $v_g$ that encodes information from the entire structure.

$$v_g = Pool\left(v_1, v_2, ..., v_n\right) \tag{7}$$

Mean pooling is adopted instead of sum pooling because it makes the graph-level representation approximately independent of the number of atoms in the slab.

**4. Output layer.** The readout phase maps the graph-level representation to the target property through a series of fully connected layers, ultimately yielding the predicted surface energy.

$$output = v_g W + b \tag{8}$$

## 2.3. Training protocol

The models were implemented using PyTorch and PyTorch Geometric. The dataset was divided into training, validation and test sets in an 8:1:1 ratio. Model optimization was performed by minimizing the L1 loss of the predicted surface energies using the Adam optimizer, with an initial learning rate of $3 \times 10^{-5}$ and a batch size of 128. The learning rate was adjusted using the ReduceLROnPlateau scheduler, which reduced it by a factor of two when the validation error ceased to improve. Training was conducted for 400 epochs, after which the checkpoint with the lowest validation error was selected for a single evaluation on the test set.

## 2.4. Surface energies and Wulff construction

Surface energies[3,9] were obtained from stoichiometric slabs as

$$\gamma = \frac{E_{slab} - n \cdot E_{OUC}}{2A} \tag{9}$$

where $E_{slab}$ is the total energy of the slab, $E_{OUC}$ is the energy per formula unit of the orientation-consistent bulk cell, n is the number of formula units in the slab, and A is the area of one surface.

According to the Gibbs–Wulff theorem, the equilibrium morphology can be predicted from the surface energies of different crystallographic facets. The Wulff construction is mathematically expressed as follows:

$$\frac{\gamma_{hkl}}{r_{hkl}} = const \tag{10}$$

where $r_{hkl}$ is the perpendicular distance from the crystal center to the hkl facet, and $\gamma_{hkl}$ is its corresponding surface energy.

At thermodynamic equilibrium, the Wulff construction determines not only the geometric shape of a crystal but also the relative area fractions of its exposed facets. The area fraction $f_i$ of an individual facet is calculated as follows:

$$f_i = \frac{A_i}{\sum_j A_j} \tag{11}$$

To facilitate comparison with experimental measurements, the weighted surface energy $\gamma_w$, as introduced by Tran et al.[3], can be calculated by weighting the surface energy of each facet by its corresponding area fraction, as follows:

$$\gamma_w = \sum_i \gamma_i f_i \tag{12}$$

The surface energy anisotropy $\alpha_\gamma$ is defined in terms of the facet-specific surface energies, their weighted average and the corresponding area fractions, as follows:

$$\alpha_\gamma = \frac{\sqrt{\sum_i (\gamma_i - \gamma_w)^2 f_i}}{\gamma_w} \tag{13}$$

A commonly used measure of morphological anisotropy is the shape factor $\eta$, defined as follows:

$$\eta = \frac{A}{V^{\frac{3}{2}}} \tag{14}$$

where A and V are the surface area and volume of the Wulff shape, respectively.

## 2.5. DFT calculations

All reference energies were computed with the Vienna Ab initio Simulation Package (VASP)[8] using the projector augmented-wave (PAW) method[54] and the Perdew–Burke–Ernzerhof (PBE) exchange–correlation functional.[55] The plane-wave kinetic-energy cutoff was set to 520 eV. Brillouin-zone integration was performed using Gaussian smearing with a width of $\sigma = 0.05$ eV and a Monkhorst–Pack (k-point) mesh generated at a reciprocal-space density of $2\pi \times 0.03$ $Å^{-1}$ along the two periodic directions; a single k-point was used along the surface normal. [56] Electronic and ionic convergence criteria were $10^{-6}$ eV and 0.02 eV $Å^{-1}$, respectively. A dipole correction was applied along the surface normal for all slab calculations, and all slabs were separated by at least 15 Å of vacuum.

# 3. Results and discussion

## 3.1. Accuracy and the role of SGCNN

Figs. 3a and 3b compare the predictive performance of the conventional crystal graph and the surface graph on the held-out test set. The CGCNN model, trained using the same dataset and protocol, achieves a mean absolute error (MAE) of 8.6 meV $Å^{-2}$, with an $R^2$ value of 0.878. Although this accuracy provides a useful baseline, comparable to that reported for CGCNN predictions of bulk formation energies when differences in energy scale are taken into account, and substantially better than the discrepancies among the three source databases,[22,57,58] its prediction errors exhibit a systematic pattern. As shown in Fig. 3a, the residuals are not randomly distributed but tend to increase with surface energy. Underpredictions are concentrated towards the high-energy end of the distribution, where the density of dangling bonds is generally higher.

SGCNN further reduces the MAE to 7.6 meV $Å^{-2}$, while maintaining a nearly unchanged $R^2$ value of 0.880. However, this modest improvement in the aggregate metric belies a more substantial change in the residual distribution. In particular, the high-energy tail is markedly compressed: points that CGCNN underpredicted by 20–30 meV $Å^{-2}$ are brought closer to the diagonal, and the slope of the regression of predicted against reference surface energies approaches unity. This behavior is consistent with the hypothesis that the improvement arises from the restoration of bulk-like coordination rather than simply from increased model capacity. The underlying bias is expected to scale with the number of missing neighbors and is therefore most pronounced for open, low-coordination facets. From this perspective, the 12% reduction in MAE represents an average of relatively small improvements for close-packed facets and substantially larger improvements for low-coordination facets, which are disproportionately represented in the high-energy tail.

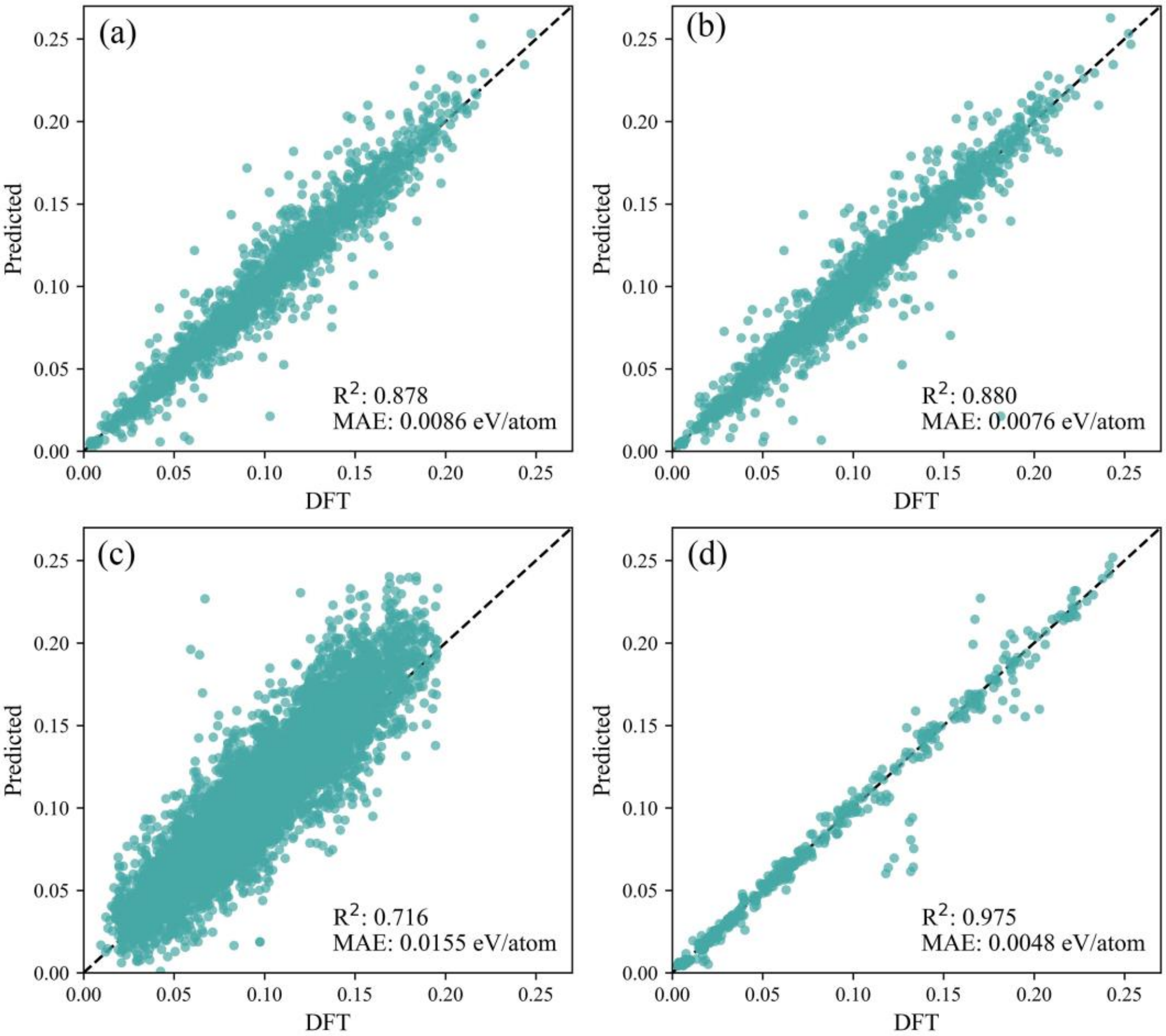

**Figure 3.** Parity plots of predicted against DFT surface energies on the held-out test set. (a) CGCNN, trained on the full data set. (b) SGCNN, trained on the full data set. (c) SGCNN trained only on unary and binary compounds and tested on ternary compounds. (d) SGCNN trained only on surfaces with maximum Miller index of one or two and tested on surfaces with maximum Miller index of three. The dashed line is the identity.

## 3.2. Extrapolation across composition

The compositional space of inorganic compounds is combinatorially vast, making dense coverage by any finite dataset impractical, regardless of its size. The practical value of a surrogate model therefore depends on its ability to learn from compositions that are computationally accessible and generalize to those for which data generation is more demanding. Ternary intermetallic provide a natural test case for this capability. Although they constitute the largest compositional class in our dataset, they also exhibit a greater diversity of distinct surface terminations per compound, making the generation of new training data particularly computationally expensive. To assess the model's ability to extrapolate across compositional complexity, we excluded all ternary surfaces from the training and validation sets, trained SGCNN exclusively on unary and binary surfaces, and evaluated its performance on the held-out ternary set.

Within its training domain, the restricted model performs comparably to the full model, achieving an MAE of 10.3 meV $Å^{-2}$ and an $R^2$ value of 0.904 on the unary and binary test set (Supplementary Fig. S1a). When applied to ternary surfaces, however, the MAE increases to 15.5 meV $Å^{-2}$, while $R^2$ decreases to 0.716 (Fig. 3c). This degradation is appreciable but remains bounded: although the MAE increases by approximately 50%, the correlation remains sufficiently strong to preserve much of the relative ranking of facets within individual compounds, which is particularly important for subsequent Wulff constructions. This loss of predictive accuracy can be attributed, in substantial part, to the reduced size of the training dataset. As shown in Fig. 1c, unary and binary surfaces account for only 54.6% of the full dataset, meaning that the restricted model is trained on just over half of the available data. The extrapolation penalty therefore reflects not only the challenge of generalizing to a more complex compositional domain but also the reduced size and coverage of the training data. Expanding the coverage of unary and binary surfaces in the training set may therefore help mitigate this penalty and improve the model's generalization to ternary compounds.

## 3.3. Extrapolation across miller index

The second extrapolation task concerns geometric rather than chemical complexity. High-index facets are numerous and can occur on real crystallites as steps, corners and truncations. They are also particularly expensive to investigate computationally, as each facet requires its own convergence tests. Despite their structural importance, high-index facets are poorly represented in existing surface databases. In our dataset, only 3.1% of the surfaces have maximum Miller indices of three or four (Fig. 1d). To assess the model's ability to generalize across crystallographic orientations, we therefore excluded all surfaces with maximum Miller indices of three or four from the training set and evaluated the resulting model on these held-out surfaces.

The restricted model achieves an in-domain MAE of 7.8 meV $Å^{-2}$, with an $R^2$ value of 0.915 (Supplementary Fig. S1b), comparable to the performance of the full model. Remarkably, its MAE on the withheld index-3 surfaces is even lower, at 4.8 meV $Å^{-2}$, with an $R^2$ value of 0.975 (Fig. 3d). This apparently counterintuitive result can be understood in terms of the structural characteristics and statistical distribution of the test subset. The index-3 surfaces retained after symmetry reduction and stoichiometry filtering are predominantly vicinal terminations of densely packed low-index planes. Their local coordination environments are therefore closely related to those of the low-index facets from which they can be viewed as being derived. Because the graph representation encodes local neighbor environments, the network can describe these stepped surfaces using structural motifs that are already represented in the training data, namely, those associated with terraces and steps. Furthermore, the index-3 subset is relatively small and exhibits a narrow surface-energy distribution, both of which can contribute to a lower MAE. The remaining pronounced deviations are concentrated in a small group of points, appearing in Fig. 3d as a vertical cluster with reference energies of approximately 0.11–0.12 eV $Å^{-2}$ and predicted values near 0.07 eV $Å^{-2}$. These outliers may correspond to surface environments that are less well represented in the training data, potentially including unusual terminations or distinct surface reconstructions.

## 3.4. Wulff morphology from predicted surface energies

A surface energy model may achieve high accuracy for individual facets yet still fail to reproduce the equilibrium crystal morphology. This distinction arises because the Wulff construction provides a nonlinear mapping from facet-specific surface energies to crystal shape: only facets that define the inner envelope contribute to the equilibrium morphology, and even a small error in the energy of a facet close to this envelope can alter which facets are retained. To assess whether the predictive accuracy of SGCNN translates into reliable morphological predictions, we compared the Wulff morphologies constructed using the predicted surface energies with those obtained from the corresponding DFT energies. Table 1 summarizes this comparison for three compounds selected to span a range of morphological anisotropy in the dataset: Si, a covalently bonded semiconductor with a relatively small set of low-index facets; AlAs, a zinc-blende compound with a polar (111) surface; and $TiCuNi_2$, a ternary Heusler-type intermetallic with a substantially larger number of competing surface terminations.

For Si, the agreement between the predicted and DFT-derived morphological descriptors is excellent. The weighted surface energy is reproduced to the reported precision (0.05 eV $Å^{-2}$), the shape factor differs by only 0.4% (5.15 versus 5.17), and the anisotropy agrees to the reported precision. Moreover, the predicted equilibrium morphology closely reproduces the DFT-derived shape, which is dominated by the (111), (110) and (100) facets. A similar level of agreement in the predicted morphology is obtained for AlAs, despite an underestimation of its weighted surface energy by 0.03 eV $Å^{-2}$, from 0.08 to 0.05 eV $Å^{-2}$. The predicted morphology successfully recovers the three dominant DFT-derived facets: (111), (110) and (210). The shape factor is also reproduced within approximately 2% (5.29 versus 5.18), while the anisotropy is overestimated by 0.01. These results indicate that, despite the discrepancy in the absolute weighted surface energy, SGCNN captures the relative surface-energy differences among competing facets sufficiently well to reproduce the overall equilibrium morphology and its associated shape descriptors.

**Table 1.** Wulff morphology obtained from DFT and from SGCNN for three representative compounds.

| Properties | Model | Si | AlAs | $TiCuNi_2$ |
| --- | --- | --- | --- | --- |
| Wulff shape | DFT | 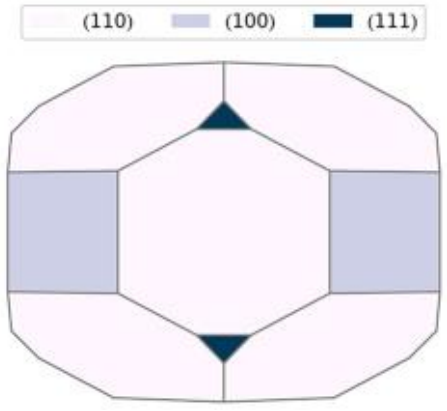 | 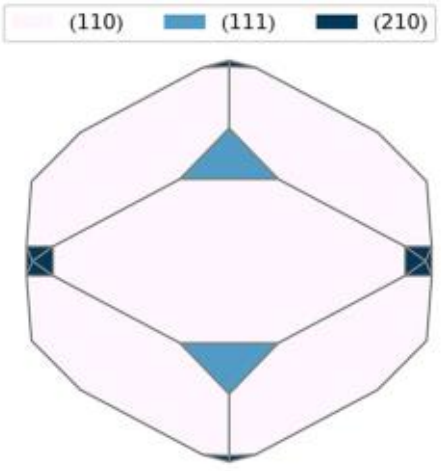 | 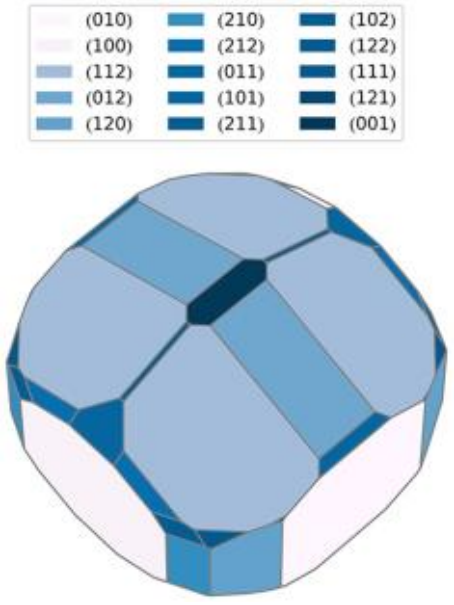 |
| | SGCNN | 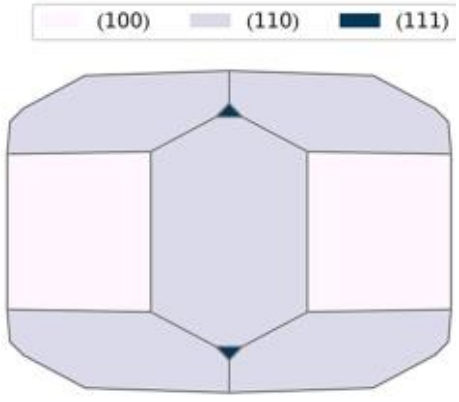 | 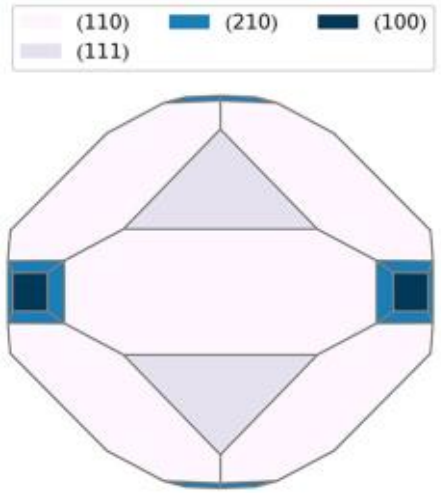 | 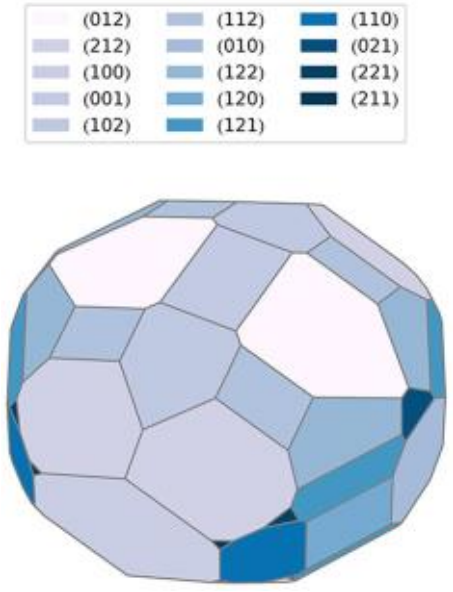 |
| Weighted surface energy | DFT | 0.05 | 0.08 | 0.13 |
| | SGCNN | 0.05 | 0.05 | 0.12 |
| Shape factor | DFT | 5.15 | 5.29 | 5.12 |
| | SGCNN | 5.17 | 5.18 | 4.97 |
| Anisotropy | DFT | 0.03 | 0.040 | 0.06 |
| | SGCNN | 0.03 | 0.05 | 0.03 |

$TiCuNi_2$ exhibits the opposite pattern. Its weighted surface energy is reproduced within 0.01 eV $Å^{-2}$ (0.13 versus 0.12 eV $Å^{-2}$), and the shape factor differs by approximately 3% (5.12 versus 4.97). However, the anisotropy decreases from 0.06 to 0.03, representing a factor-of-two reduction. This behavior is consistent with a potential limitation of surrogate models for compounds with numerous nearly degenerate surface terminations: although the model captures the average surface energy reasonably well, it underestimates the spread among individual facet energies, resulting in a predicted equilibrium morphology that is more isotropic than the DFT-derived morphology.

Consequently, the predicted Wulff polyhedron of a ternary intermetallic should be interpreted as a smoothed approximation of its underlying morphology. The dominant facets may still be identified correctly, whereas facets with relatively small area fractions may be underrepresented or absent. For preliminary screening, this level of approximation may be acceptable, as the dominant facets account for most of the exposed surface area. However, quantitative morphology predictions require explicit recalculation of the surface energies of competing terminations, particularly those close in energy.

## 3.5. Comparison with experimentally observed facets

Facet-level predictive accuracy is necessary but not sufficient to establish the practical reliability of a surface energy model. This is because experimental studies rarely report surface energies or complete equilibrium morphologies for most compounds; instead, they typically identify the crystallographic facets exposed experimentally. To assess the model against this type of experimental evidence, we compiled experimentally observed facets for twelve intermetallic compounds[1], constructed their equilibrium morphologies using the predicted surface energies, and examined whether each experimentally observed facet appeared in the corresponding predicted Wulff shape. The results are summarized in Table 2.

**Table 2.** Comparison between experimentally observed and model-predicted facets. The observed facets are those reported in the experimental literature for each compound. A check mark indicates that the facet appears on the equilibrium Wulff morphology constructed from the SGCNN energies; a cross indicates that it does not. The corresponding Wulff morphology are collected in Supplementary Table S1.

| Formula | Exp. | Predicted | Formula | Exp. | Predicted |
| --- | --- | --- | --- | --- | --- |
| GaNi | 110 | × | ZnPd | 101 | √ |
| $SnPt_3$ | 111 | × | CuPd | 111 | √ |
| | 100 | √ | $CoPt_3$ | 111 | × |
| $InNi_2$ | 212 | √ | | 100 | √ |
| | 110 | × | $In_3Pt_2$ | 102 | √ |
| $In_3Ni_2$ | 110 | × | | 110 | × |
| $InNi_3$ | 210 | √ | SnPt | 100 | √ |
| FeCo | 110 | √ | $CoNiSe_2$ | 102 | √ |
| | 221 | √ | | 101 | × |

The model reproduces at least one experimentally observed facet for 10 of the 12 compounds and recovers 11 of the 18 individual facets, corresponding to hit rates of 83% at the compound level and 61% at the facet level. Recovering an experimentally observed facet requires the model to predict a sufficiently low surface energy for that facet to place it on the inner envelope of the Wulff construction. This is a more stringent test than achieving an energy error below 10 meV $Å^{-2}$, because even a small overestimation of a facet's surface energy can exclude it entirely from the predicted equilibrium morphology. The recovery of 11 out of 18 experimentally observed facets therefore suggests that, for most of the compounds examined, the model captures the relative surface energies of competing facets with sufficient accuracy to reproduce their presence in the Wulff morphology. Moreover, experimental facet identification is inherently indirect. Facets are typically identified through electron microscopy of crystallites whose morphology reflects growth kinetics as well as equilibrium thermodynamics. Consequently, an experimentally observed facet is not necessarily an equilibrium facet, while the absence of a facet from the predicted equilibrium morphology does not necessarily indicate a model failure. The resulting facet-level hit rate of 61% should therefore be interpreted as evidence that the model captures important aspects of the surface energetics of the compounds examined, rather than as a calibrated estimate of its expected success rate for arbitrary new materials.

## 3.6. An interactive platform for surface energy and Wulff construction

A surrogate model that requires users to configure a Python environment, obtain a trained checkpoint and generate surface slabs independently may be inaccessible to much of the research community. To improve its accessibility, we developed a web-based interface that integrates the entire workflow, including structure retrieval, surface generation, surface energy prediction and Wulff construction, into a single interface (Fig. 4). The platform provides two entry points. The first queries the Materials Project for structures matching a user-specified chemical system, using a user-provided API key, and returns the corresponding entries. The second allows users to upload a local crystal structure file. Both routes lead to a common parameter panel, which exposes three key user-adjustable parameters: the maximum Miller index, slab thickness and vacuum spacing. Other settings, including the graph cutoff radius, symmetry tolerance and surface termination enumeration rules, are fixed at the values used during model training to maintain consistency between the training and inference conditions.

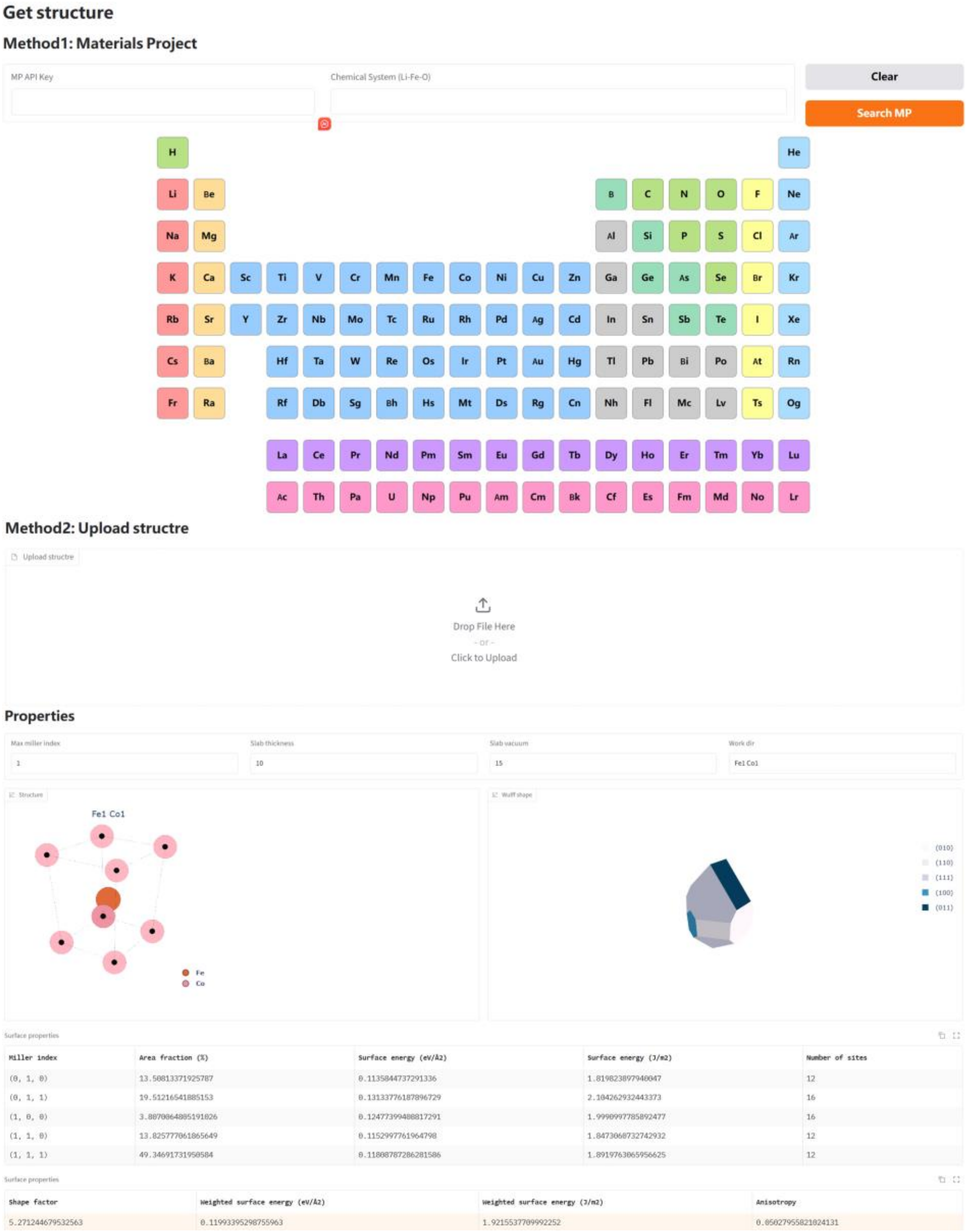

Surface properties

| Miller index | Area fraction (%) | Surface energy (eV/Å2) | Surface energy (J/m2) | Number of sites |
| --- | --- | --- | --- | --- |
| (0, 1, 0) | 13.50813371925787 | 0.1135844737291336 | 1.819823897940047 | 12 |
| (0, 1, 1) | 19.51216541885153 | 0.13133776187896729 | 2.104262932443373 | 16 |
| (1, 0, 0) | 3.8070064805191026 | 0.12477399408817291 | 1.9990997785892477 | 16 |
| (1, 1, 0) | 13.825777061865649 | 0.1152997761964798 | 1.8473060732742932 | 12 |
| (1, 1, 1) | 49.34691731950584 | 0.11808787286281586 | 1.8919763065956625 | 12 |

Surface properties

| Shape factor | Weighted surface energy (eV/Å2) | Weighted surface energy (J/m2) | Anisotropy |
| --- | --- | --- | --- |
| 5.271244679532563 | 0.11993395298755963 | 1.9215537709992252 | 0.05027955821024131 |

**Figure 4.** The web interface for surface energy prediction and Wulff construction. The upper panel accepts a structure either from the Materials Project, by chemical system, or as an uploaded file; the middle panel exposes the maximum Miller index, slab thickness, and vacuum spacing; the lower panels show the input structure, the equilibrium Wulff polyhedron colored by facet, the per-facet surface energies and area fractions, and the summary descriptors.

Once the parameters have been specified, the backend enumerates all symmetry-inequivalent stoichiometric surface terminations, constructs the surface graphs described in Section 2.2, evaluates their surface energies in a single batched forward pass and uses the resulting predictions to perform the Wulff construction. The output page is organized into three panels. The first displays the input crystal structure as an interactive three-dimensional model, accompanied by an elemental legend. The second presents the resulting Wulff polyhedron, with individual facets distinguished by color, interactive rotation and their corresponding Miller indices listed alongside. The third provides a facet-resolved table reporting the area fraction, surface energy per unit area of one surface, and number of surface sites for each facet, followed by the three summary descriptors defined in Section 2.4: the shape factor, weighted surface energy and surface energy anisotropy. The entire workflow, from chemical formula input to predicted equilibrium morphology, is completed within seconds on a single GPU, compared with the substantially longer DFT calculations required to construct the same morphology.

# 4. Conclusions

We have shown that the standard crystal graph representation is structurally ill-suited to surfaces, because the vacuum that terminates a slab also terminates the neighbor shells on which the graph is built. Embedding the bulk crystal into the slab graph restores those shells exactly, at negligible cost, and the resulting surface graph convolutional neural network reduces the mean absolute error of predicted surface energies from 8.6 to 7.6 meV $Å^{-2}$ on a data set of close to $1.8 \times 10^4$ surfaces spanning 76 elements. We further demonstrate that the model trained on computationally cheaper surfaces can be extrapolated to complex surfaces that are expensive to calculate. For instance, training on only unary and binary compounds yields reasonably predictive performance for multicomponent surfaces (15.5 meV $Å^{-2}$); training exclusively on facets with Miller indices of 1 or 2 limits the prediction error for higher-index facets to within 4.8 meV $Å^{-2}$. Propagated through the Wulff construction, the predicted energies reproduce the weighted surface energy, shape factor, and anisotropy of representative compounds to within 0.03 eV $Å^{-2}$, 3%, and 0.03, and they recover 11 of the 18 facets that have been observed experimentally for 10 of 12 intermetallic compounds. Combined with the web interface described in Section 3.6, the model makes surface energies and equilibrium morphologies available on the timescale of a database query rather than a research project, and it does so with an accuracy that is, for the dominant facets that determine morphology, comparable to the underlying DFT.

# Notes

The authors declare no competing financial interest.

# ACKNOWLEDGMENTS

This work was supported by the Natural Science Foundation of Sichuan Province (2026NSFSC0812), Talent Introduction Plan of Xihua University (ZX20260047), and the Sichuan Science and Technology Program (2024ZYD0167).

## Code Availability

The code used for training and prediction is publicly available at https://github.com/clqin-newbie/SGCNN.git.